\documentclass[epj,nopacs]{svjour}
\usepackage[T1]{fontenc}
\usepackage{lmodern}
\usepackage{amssymb,amsmath,mathrsfs,bm,graphicx,xcolor}
\usepackage[numbers,sort&compress]{natbib}
\usepackage{microtype}
\usepackage[switch]{lineno}
\usepackage[hidelinks]{hyperref}
\providecommand{\apj}{Astrophys. J.}
\providecommand{\apjl}{Astrophys. J. Lett.}
\providecommand{\aj}{Astron. J.}
\providecommand{\aap}{Astron. Astrophys.}
\providecommand{\mnras}{Mon. Not. R. Astron. Soc.}
\providecommand{\araa}{Annu. Rev. Astron. Astrophys.}

\begin{document}
\title{Microlensing signatures of ghost-star formation}
\author{A. Núñez-Castiñeyra\inst{1}\thanks{\email{nunezca@iap.fr}} \and J. Ospino\inst{2}\thanks{\email{j.ospino@usal.es}} \and L. A. Núñez\inst{3,4}\thanks{\email{lnunez@uis.edu.co}}}
\institute{Institut d'Astrophysique de Paris, Sorbonne Université, 75014 Paris, France \and Departamento de Matemática Aplicada and Instituto Universitario de Física Fundamental y Matemáticas, Universidad de Salamanca, Salamanca 37007, Spain \and Escuela de Física, Universidad Industrial de Santander, Bucaramanga 680002, Colombia \and Departamento de Física, Universidad de Los Andes, Mérida 5101, Venezuela}
\date{Received: date / Revised version: date}

\abstract{The idea that a given amount of matter could be configured so that its total gravitational mass is arbitrarily small dates back to the 1960s, and recent exact solutions of the Einstein field equations show that configurations with zero total mass are possible in general relativity, these configurations are known as ghost stars. They require a negative energy density in part of the fluid, and whether they form in nature is unknown. A static ghost star does not deflect light, but its formation requires the mass of the progenitor to decrease, and a microlensing event with a forming ghost star as the lens departs from the constant-mass point-lens model and should be distinguishable. Aiming at characterizing the observability of such event we compute the photometric and astrometric signals of a $1.4\,M_\odot$ neutron-star lens that undergo recent formation into a ghost star, with the time scale of mass loss $\tau$ as a free parameter, and fit constant-mass models to simulated Roman data for common Einstein crossing times. Photometry rejects the constant-mass model at $5\sigma$ for $\tau$ up to between $200$ and $500\,t_E$, equivalent to a change of about $1\%$ in the lens mass during the event. Astrometry alone is less sensitive, but it can test whether a photometric asymmetry arises from a decreasing Einstein radius. Although a detection by Roman is unlikely, these results define the signature by which such an event could be recognised.
}
\maketitle
%\linenumbers

\section{Introduction}

Most measured neutron-star masses come from binary systems, through pulsar timing, X-ray observations, gravitational waves or the orbital motion of the companion, and therefore do not sample the isolated population~\cite{OzelFreire2016}. Gravitational microlensing gives access to isolated neutron stars, because the signal depends on the mass of the lens and not on its luminosity~\cite{Paczynski1996}. The light curve alone rarely determines this mass, and in photometry neutron-star events overlap with those of ordinary stars, white dwarfs and black holes~\cite{Kaczmarek2022,Kaczmarek2025}. The displacement of the image centroid removes much of this ambiguity: it provides the angular Einstein radius, which together with the microlensing parallax yields the mass~\cite{DominikSahu2000,Gould2004}. The Nancy Grace Roman Space Telescope will measure both signals in its Galactic Bulge Time Domain Survey, where about $100$ of the detected events are expected to be produced by isolated neutron stars~\cite{Kaczmarek2026}.

These measurements assume that the mass of the lens is constant during the event. Neutron stars are the most suitable lenses in which to test this assumption. With a compactness $GM/(Rc^2)\simeq0.17$ for $M=1.4\,M_\odot$ and $R=12$~km, compared with $\sim10^{-4}$ for a white dwarf and $\sim10^{-6}$ for a main-sequence star, they are the most compact lenses made of matter i.e. not black holes, and gravity contributes a larger fraction of their total mass than in any other star. Black holes are more compact, but have no fluid interior whose configuration could change. Isolated neutron stars are also faint, so that in most cases the lens does not contribute to the observed flux. A decrease in the mass of the lens would reduce its Einstein radius during the event, and would therefore alter the magnification and the centroid shift together.

General relativity allows the extreme case, in which the total mass falls to zero although the fluid remains. The gravitational mass of a bound body is smaller than the mass of its constituents, because the gravitational binding energy contributes negatively, and the question of whether matter can be configured so that this reduction leaves an arbitrarily small total mass dates back to the 1960s~\cite{Zeldovich1962,ZeldovichNovikov1971}. Recent exact solutions of the Einstein field equations show that the limit of zero total mass can be reached~\cite{Herrera2024}. These configurations, known as ghost stars, exist as static solutions and also arise in dissipative evolution~\cite{Herrera2024B}, including as its end state~\cite{Herrera2025}.

A vanishing total mass requires the energy density to be negative in some region of the fluid~\cite{Herrera2024,Herrera2024B}, which places ghost stars within the unresolved discussion of negative energy densities in gravitating systems~\cite{Bondi1957,AlbalahiEtal2026,GuilabertEtal2026}. No known process is predicted to form them, and whether they exist can only be settled by observation. The tests proposed so far rely on the shadow of the object, the absence of gravitational redshift of its surface emission, and the radiation emitted as the total mass changes~\cite{Herrera2024B,Herrera2025}. Microlensing, already considered as a probe of other exotic objects such as natural wormholes~\cite{Cramer1995,Safonova2002}, offers a complementary test that responds directly to the gravitational mass. A static ghost star, however, has no mass and does not deflect light. The observable phase is its formation, during which the mass of the lens decreases.

We compute the photometric and astrometric microlensing signals of a neutron-star lens with an initial mass of $1.4\,M_\odot$ that loses mass as it forms a ghost star. The mass follows the late-time law of the formation model of Ref.~\cite{Herrera2025}, with the time scale of mass loss $\tau$ treated as a free parameter. We then fit constant-mass models to a grid of  simulated events for Einstein crossing times from $10$ to $160$~d consistent with Roman projections, with and without microlensing parallax and blending, to determine for which $\tau$ and formation epochs the mass loss can be detected. Section~\ref{sec:ghost} summarises the properties of ghost stars and the mass measured by a lens. Section~\ref{sec:microlensing} presents the microlensing formalism and the signals expected during formation. Section~\ref{sec:discussion} gives the detection limits and discusses how to distinguish mass loss from competing effects, and Sec.~\ref{sec:conclusions} presents the conclusions. 

\section{Ghost star basics}\label{sec:ghost}
The time scale on which the mass of a forming ghost star changes in an explicit formation model is derived in Appendix~\ref{AppendixFormation}.For this section we use geometrized units, $G=c=1$, and the metric signature $(-,+,+,+)$. 

In comoving coordinates, the interior spacetime is described by
\begin{equation}
  \mathrm{d}s^2=-A^2\,\mathrm{d}t^2+B^2\,\mathrm{d}r^2
  +R^2\left(\mathrm{d}\theta^2+\sin^2\theta\,\mathrm{d}\phi^2\right),
  \label{eq:metric}
\end{equation}
where $A$, $B$ and the areal radius $R$ are functions of $t$ and the radial marker $r$. The field equations, $G_{\alpha\beta}=8\pi T_{\alpha\beta}$, and their explicit components are given in Refs.~\cite{Herrera2024B,Herrera2025}.

We describe the compact object as in the formation model of Ref.~\cite{Herrera2025}: a spherically symmetric, locally anisotropic fluid with radial heat flow, bounded from outside by a surface $\Sigma^{(e)}$ and from inside by the boundary $\Sigma^{(i)}$ of a central vacuum cavity. Its energy-momentum tensor is
\begin{equation}
T_{\alpha\beta}=(\mu+P_\perp)V_\alpha V_\beta+P_\perp g_{\alpha\beta}
+(P_r-P_\perp)\chi_\alpha\chi_\beta+q_\alpha V_\beta+V_\alpha q_\beta ,
\label{eq:Tab}
\end{equation}
where $\mu$ is the energy density, $P_r$ and $P_\perp$ the radial and tangential pressures, $q^\alpha=qB^{-1}\delta^\alpha_1$ the heat flux, $V^\alpha~=~A^{-1}\delta^\alpha_0$ the four-velocity and $\chi^\alpha$ the unit radial vector. The fluid is shearing, with shear scalar $\sigma=A^{-1}(\dot B/B-\dot R/R)$; the model imposes $B=1$, so that $\sigma=-U/R$ and the fluid cannot reach the centre~\cite{Herrera2025}.

The gravitational mass contained within the comoving shell $r$ is measured by the Misner-Sharp mass function~\cite{MisnerSharp1964},
\begin{equation}
  m(t,r)=\frac{R}{2}\left[1+\left(\frac{\dot R}{A}\right)^2
  -\left(\frac{R'}{B}\right)^2\right],
  \label{eq:MSmass}
\end{equation}
where dots and primes denote partial derivatives, $\partial_t$ and $\partial_r$, respectively. 

Introducing the fluid velocity  $U\equiv\dot R/A$ and $E~\equiv~R'/B=(1+U^2-2m/R)^{1/2}$, the field equations give $m'=4\pi\left(\mu+qU/E\right)R^2R'$, which integrates to
\begin{equation}
  m(t,r)= 4\pi\int_{r_i}^{r}\left(\mu+q\,\frac{U}{E}\right)R^2R'\,\mathrm{d}r .
  \label{eq:massint}
\end{equation}
Here $r_i$ labels $\Sigma^{(i)}$. In the model of Ref.~\cite{Herrera2025} the Darmois conditions fail on $\Sigma^{(i)}$, which therefore carries a thin shell, and $m(t,r_i^{+})\neq0$.

Outside the matter configuration, the spacetime of a radiating sphere is described by the Vaidya metric~\cite{Vaidya1951},
\begin{equation}
  \mathrm{d}s^2=-\left[1-\frac{2M(v)}{\bar r}\right]\mathrm{d}v^2
  -2\,\mathrm{d}v\,\mathrm{d}\bar r
  +\bar r^{\,2}\left(\mathrm{d}\theta^2+\sin^2\theta\,\mathrm{d}\phi^2\right),
  \label{eq:vaidya}
\end{equation}
where $\bar r$ is the exterior areal radius, $v$ is the retarded time and $M(v)$ is the total mass. It describes outgoing null radiation with energy-momentum tensor
$T_{\alpha\beta}~=~-(4\pi\bar r^{\,2})^{-1}(\mathrm{d}M/\mathrm{d}v)\,
k_\alpha k_\beta$, with $k_\alpha=-\partial_\alpha v$. The luminosity received by distant observers is
\begin{equation}
  L_\infty=-\frac{\mathrm{d}M}{\mathrm{d}v},
  \label{eq:luminosity}
\end{equation}
and the null energy condition for the exterior radiation requires $\mathrm{d}M/\mathrm{d}v\le 0$. In the absence of thin shells, the Darmois conditions on $\Sigma^{(e)}$ impose~\cite{Herrera2024B,Herrera2025}
\begin{equation}
  m(t,r_\Sigma)\overset{\Sigma}{=}M(v),\qquad
  q\overset{\Sigma}{=}P_r ,
  \label{eq:darmois}
\end{equation}
whereas a thin shell on $\Sigma^{(e)}$ produces a jump in the mass function across the boundary, determined by the surface energy-momentum of the shell~\cite {Israel1966}.

The consequences of Eqs.~(\ref{eq:vaidya}) to~(\ref{eq:darmois}) follow directly and are central to the rest of the paper. For a light ray with impact parameter $b\gg R_\Sigma$ and $b\gg M$, the weak-field deflection angle is $\hat\alpha\simeq 4M(v_b)/b$, where $v_b$ is the retarded time at which the ray passes the lens, provided $M$ changes little while the ray traverses the region $|z|\lesssim b$ in which most of the deflection accumulates. More generally, the lens responds to the mass-energy enclosed by the cylinder of radius $b$: energy that has left $\Sigma^{(e)}$ but still lies within this cylinder continues to contribute to the deflection. Microlensing thus measures $M(v)$ directly, and ghost-star physics enters the lensing signal only through the time dependence of $M$.

In the formation model the conditions~(\ref{eq:darmois}) hold on $\Sigma^{(e)}$ only as $t\to\infty$; during the evolution $q\neq P_r$ there, and $\Sigma^{(e)}$ carries a thin shell~\cite{Herrera2025}. The mass measured outside then depends on the surface energy of the shell. We assume that the angular component of the extrinsic curvature is continuous across $\Sigma^{(e)}$, so that
\begin{equation}
M(v)\overset{\Sigma^{(e)}}{=}m(t,r_{\Sigma(e)}) ,
\label{eq:Mshell}
\end{equation}
and the shell has vanishing surface energy density and a non-vanishing surface pressure~\cite{Israel1966}. Equation (\ref{eq:Mshell}) assumes that the mass law below is the mass seen by a lens.

\section{Microlensing: Theoretical Framework}\label{sec:microlensing}

Gravitational microlensing occurs when a compact foreground object passes close enough to the line of sight to a background source. The foreground object deflects the light of the source, producing multiple images that, for stellar-mass lenses at Galactic distances, are generally unresolved. The resulting variation in the total observed flux can nevertheless be detected as a microlensing event \cite{Paczynski1986,Lee2017}.

A standard microlensing configuration consists of a point lens of mass $M$ at a distance $D_L$ from the observer and a background source at a distance $D_S$. We denote the distance between the lens and the source by $D_{LS}=D_S-D_L$. Assuming a rectilinear relative motion with transverse velocity $v_\perp$, the projected separation between the lens and the source in the lens plane is
\begin{equation}
r_0(t)=\sqrt{b^2+\left[v_\perp(t-t_0)\right]^2},
\end{equation}
where $b$ is the minimum projected separation and $t_0$ is the time of closest approach.

The characteristic scale of the lensing configuration is the Einstein radius \cite{Einstein1936,Paczynski1986},
\begin{equation}\label{eq:einstein_radius}
R_E=
\sqrt{
\frac{4GM}{c^2}
\frac{D_LD_{LS}}{D_S}
}.
\end{equation}
The projected lens-source separation can then be expressed in units of the Einstein radius as
\begin{equation}
u(t)=\frac{r_0(t)}{R_E}.
\end{equation}
The minimum dimensionless impact parameter is defined as
\begin{equation}
u_0=\frac{b}{R_E},
\end{equation}
while the Einstein crossing time is
\begin{equation}
t_E=\frac{R_E}{v_\perp}.
\end{equation}

The Einstein crossing time corresponds to the time required for the relative lens-source motion to cover one Einstein radius. The dimensionless source trajectory can therefore be written as \cite{Paczynski1986,Gould2000}
\begin{equation}\label{eq:u}
u(t)=
\sqrt{
u_0^2+
\left(\frac{t-t_0}{t_E}\right)^2
}.
\end{equation}

For a point-mass lens, the lens equation produces two images of the background source. Their positions in the lens plane are
\begin{equation}
r_{\pm}(t)=
\frac{R_E}{2}
\left[
u(t)\pm\sqrt{u(t)^2+4}
\right].
\end{equation}

The two images, $A_+$ and $A_-(u)$, are generally not spatially resolved in photometric microlensing. Their superposition results in an observed magnification given by:
\begin{equation}\label{eq:magnification}
A(u)=A_+(u)+A_-(u) = \frac{u^2+2}{u\sqrt{u^2+4}}.
\end{equation}

Thus, for a point source and a point lens, the total magnification depends only on the dimensionless projected separation $u$ \cite{Paczynski1986,WittMao1994}. Assuming a rectilinear trajectory, $A[u(t)]$ with $u(t)$ from Eq.~(\ref{eq:u}) gives the standard Paczy\'nski light curve.

For a point lens with rectilinear relative motion, the resulting light curve is symmetric around $t=t_0$ \cite{Paczynski1986}, as shown by the solid line the top panel of Fig.~\ref{fig:phot_ghost}. Its shape is characterized by the minimum impact parameter $u_0$ and the Einstein crossing time $t_E$. Since $R_E\propto M^{1/2}$, the event time scale also scales as $t_E\propto M^{1/2}$ for fixed lens geometry and transverse velocity.

Aside from the photometric aspects of the lensing event, microlensing produces an astrometric displacement of the apparent source position. Although the two lensed images are generally unresolved, their magnification-weighted centroid is displaced relative to the unlensed source position. The magnitude of this displacement for a point lens is
\begin{equation}
\delta(t) = \frac{u(t)}{u^2(t)+2}\theta_E ,
\label{eq:centroid_shift}
\end{equation}
where $\theta_E=R_E/D_L$ is the angular Einstein radius \cite{Hog1995}.
For a constant-mass point lens undergoing rectilinear relative motion, the corresponding two-dimensional centroid trajectory traces the standard astrometric microlensing ellipse shown in a solid line in Fig.~\ref{fig:astro_ghost}. Thus, the same lensing geometry yields two complementary observables: the photometric magnification $A(t)$ and the astrometric centroid displacement $\delta(t)$.

\subsection{Neutron stars as microlensing lenses}

The radius of a neutron star, $\sim12$~km, is negligible compared with Galactic Einstein radii of a few AU ($R_E\simeq4.8$~AU for the reference event below), so the lens can be treated as a point mass whose signal depends only on its gravitational mass and the lens-source geometry. Its flux is expected to be negligible, so the lens does not blend the source, and natal kicks give it a relatively large proper motion and a correspondingly short Einstein crossing time~\cite{Hobbs2005}.

The Roman Galactic Bulge Time Domain Survey will measure light curves and centroid shifts simultaneously at high cadence and is expected to detect about $11\,000$ events with measurable photometric and astrometric signals, about $100$ of which are produced by isolated neutron stars. Combined with the microlensing parallax, the astrometric measurement of $\theta_E$ yields the lens mass, which distinguishes neutron-star lenses from other lens populations~\cite{Kaczmarek2026}.

\begin{figure}[t]
\centering
\includegraphics[width=0.44\textwidth]{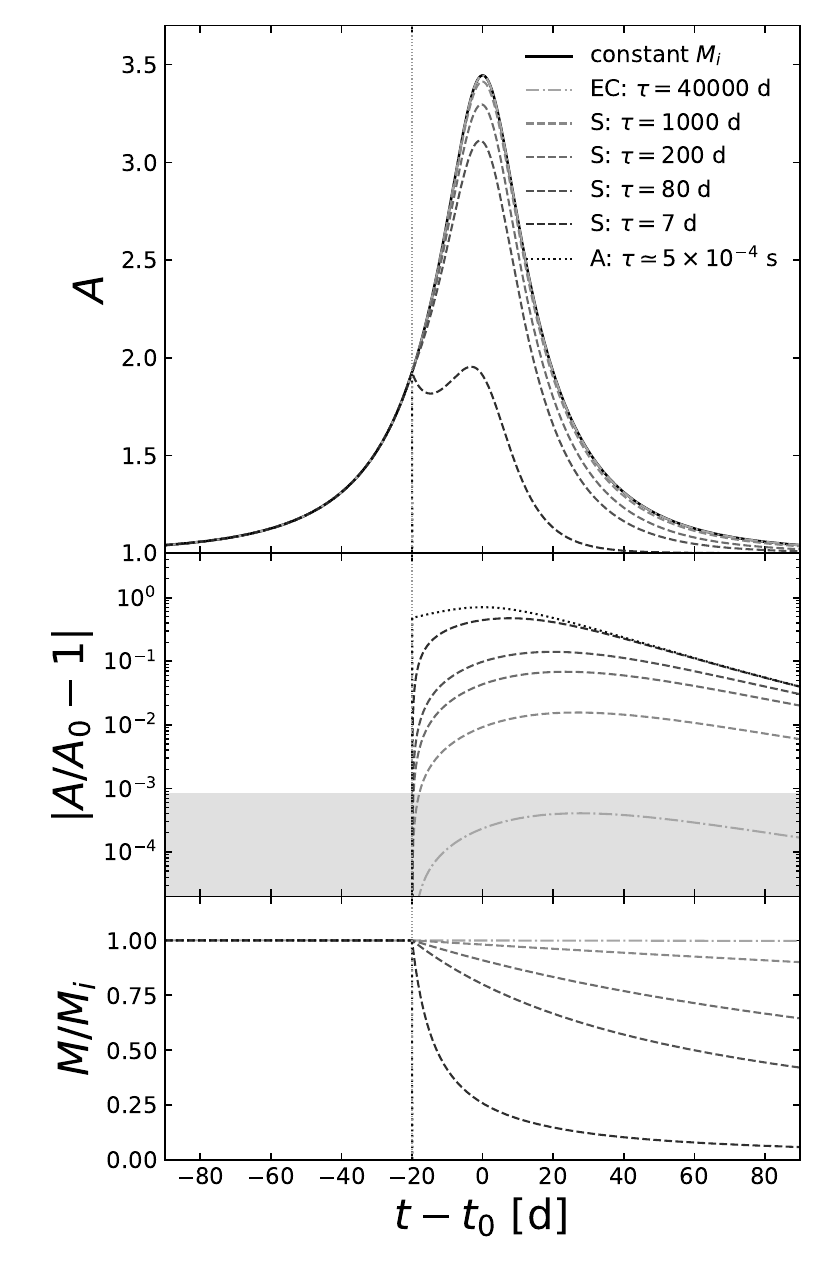}
\caption{Photometric microlensing signal of a lens undergoing ghost-star formation, Eq.~(\ref{eq:Mt}), for the reference event ($M_i=1.4\,M_\odot$, $t_{E,i}=40$~d, $u_0=0.3$). Top: magnification. Middle: absolute fractional departure from the constant-mass event, $|A/A_0-1|$; the shaded band marks the daily-stacked Roman photometric uncertainty $\sigma_A$. Bottom: lens mass. The dotted vertical line marks the formation epoch $t_f=t_0-20$~d. EC: effectively constant regime ($\tau=4\times10^{4}$~d); S: smooth regime ($\tau=1000$, $200$, $80$ and $7$~d); A: abrupt regime ($\tau\simeq5\times10^{-4}$~s).}
\label{fig:phot_ghost}
\end{figure}

\begin{figure}[t]
\centering
\includegraphics[width=0.44\textwidth]{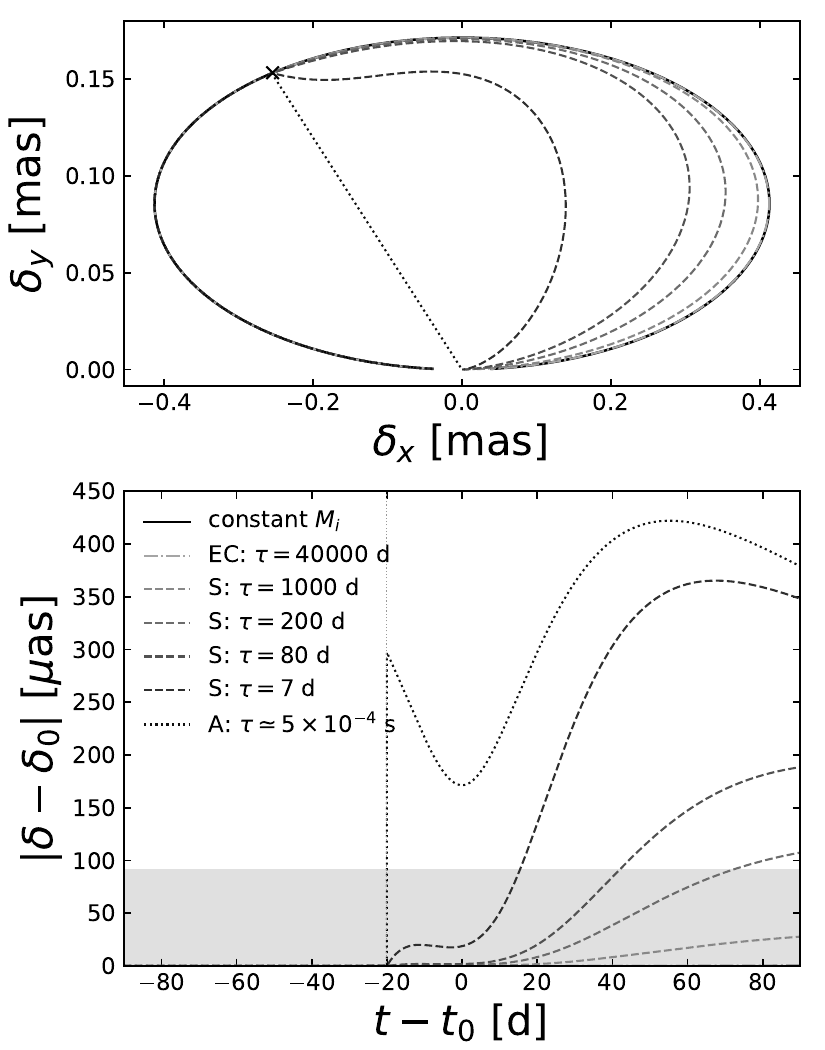}
\caption{Astrometric microlensing signal for the cases of Fig.~\ref{fig:phot_ghost}. Top: centroid trajectories; the solid line is the constant-mass ellipse and the cross marks the position at $t_f$. We compute trajectories over $t_0\pm30\,t_{E,i}$ to show the full ellipse, and the two axes have different scales. Bottom: departure from the constant-mass centroid, $|\delta-\delta_0|$, over the window of Fig.~\ref{fig:phot_ghost}; the shaded band marks the daily-stacked Roman astrometric uncertainty $\sigma_\delta$.}
\label{fig:astro_ghost}
\end{figure}

As the reference event, we take a constant-mass neutron star with $M_{\rm NS}=1.4\,M_\odot$ in the Galactic disc, at $D_L=4$~kpc, lensing a bulge source at $D_S=8$~kpc, with $u_0=0.3$ and $t_E=40$~d, which imply $v_\perp\simeq207\,{\rm km\,s^{-1}}$. Its light curve and centroid track (solid lines in Figs.~\ref{fig:phot_ghost} and \ref{fig:astro_ghost}) are the baseline against which the mass-loss cases below are compared.

\subsection{Microlensing during ghost-star formation}\label{sec:ghost_signal}

%In the formation model of Ref.~\cite{Herrera2025}, the mass-loss time scale is fixed by the mass and size of the object: $\tau\simeq25\,{\rm d}\,(R_\infty/R_\odot)^2(M/M_\odot)^{-1}$. For a neutron-star radius this gives $\tau\sim10^{-3}$~s, so a neutron star can only appear in the abrupt regime. The smooth cases shown here ($\tau=7$ to $1000$~d) would require $R_\infty\simeq0.6$ to $7\,R_\odot$ for $M_i=1.4\,M_\odot$. We therefore adopt only the functional form of $M(t)$ from the model and treat $\tau$ as a free parameter, keeping $M_i=1.4\,M_\odot$ and a neutron-star lens geometry. Whether other choices of the free functions in Ref.~\cite{Herrera2025} allow slower mass loss for neutron-star radii is an open question.

To describe the lens mass, we adopt the late-time mass law of the ghost-star formation model of Sec.~\ref{sec:ghost}. If the formation begins at $t_f$, the gravitational mass of the lens evolves as
\begin{equation}
M(t)=
\begin{cases}
M_i, & t<t_f,\\[4pt]
\dfrac{M_i}{1+(t-t_f)/\tau}, & t\ge t_f,
\end{cases}
\label{eq:Mt}
\end{equation}
where $M_i$ is the mass before formation begins and $\tau$ is the mass-loss time scale. For $t\ge t_f$, Eq.~(\ref{eq:Mt}) is the leading-order prediction of the model of Ref.~\cite{Herrera2025} [Eq.~(\ref{eq:Mlate})], with the reference epoch set to $t_f$. The constant mass before $t_f$ is an additional assumption, since the model does not describe the object before its formation begins. The mass decreases as a power law rather than exponentially: it halves after one $\tau$ and reaches the ghost state, $M=0$, only asymptotically. Following the discussion above, we treat $\tau$ as a free parameter and adopt $M_i=1.4\,M_\odot$ for the reference event.

The mass evolution is described in more detail in Appendices~\ref{AppendixBreaking} and~\ref{AppendixFormation}. 

The time dependence of the mass enters the lensing observables only through the angular Einstein radius, $\theta_E(t)=\theta_{E,i}\,[M(t)/M_i]^{1/2}$, where $\theta_{E,i}$ is its value for $M_i$. The angular separation between the lens and source, $\beta(t)=r_0(t)/D_L$, is set by the relative motion and does not depend on mass. The normalised separation therefore becomes $u(t)=\beta(t)/\theta_E(t)=u_i(t)\,[M_i/M(t)]^{1/2}$, where $u_i(t)$ is the separation for constant mass $M_i$ [Eq.~(\ref{eq:u}) with $t_E=t_{E,i}$]. The magnification follows from Eq.~(\ref{eq:magnification}) with this $u(t)$. For the centroid shift, Eq.~(\ref{eq:centroid_shift}), the product $u\,\theta_E=\beta$ does not depend on the mass, so that
\begin{equation}
\delta(t)=\frac{\beta(t)}{u^2(t)+2},
\label{eq:delta_beta}
\end{equation}
and the mass enters only through $u^2$ in the denominator. The fractional response of each observable to a change in mass at fixed geometry is
\begin{equation}
\frac{\partial\ln A}{\partial\ln M}=\frac{4}{(u^2+2)(u^2+4)},\qquad
\frac{\partial\ln\delta}{\partial\ln M}=\frac{u^2}{u^2+2}.
\label{eq:response}
\end{equation}
Near closest approach ($u\ll1$) the magnification responds as $A\propto M^{1/2}$, whereas the centroid shift, $\delta\simeq\beta/2$, is insensitive to the mass. Far from it ($u\gg1$) the situation is reversed: the fractional change in $A$ vanishes as $u^{-4}$, while $\delta\simeq\theta_E^2/\beta\propto M$. The two responses are equal at $u\simeq0.91$. Photometry is therefore most sensitive to mass loss near the event peak, while astrometry is most sensitive in its wings.

As $\tau$ is the time over which the lens loses half of its mass, the behaviour of the event is set by its ratio to the event time scales. We distinguish three regimes along this continuum: \emph{abrupt}, $\tau\lesssim2R_E/c$, in which the lens disappears during the event; \emph{smooth}, $2R_E/c\ll\tau\lesssim100\,t_E$, in which the Einstein radius shrinks while the event is observed; and \emph{effectively constant}, $\tau\gtrsim100\,t_E$. The boundaries are indicative rather than sharp.

We compare the signals with the expected precision of the Roman Galactic Bulge Time Domain Survey, 10~mmag in photometry and 1~mas in astrometry per exposure at a 12.1-minute cadence; stacking the $N=119$ exposures taken within 24~h~\cite{Kaczmarek2026} gives $\sigma_A\simeq8.4\times10^{-4}$ in fractional magnification and $\sigma_\delta\simeq92\,\mu$as in centroid shift. For the reference event, $\theta_{E,i}\simeq1.19$~mas and $2R_{E,i}/c\simeq1.3$~h, and we let formation begin at $t_f=t_0-20$~d. This choice is illustrative: $t_f$ and $\tau$ are the two parameters that determine the signal, and Sec.~\ref{sec:fitmaps} covers the full range of $t_f$ relative to $t_0$. Six values of $\tau$ bracket the detection thresholds: $4\times10^{4}$~d (effectively constant); $1000$, $200$, $80$ and $7$~d (smooth); and $5\times10^{-4}$~s (abrupt), of the order the formation model gives for a neutron-star radius.

Fig.~\ref{fig:phot_ghost} shows examples of these regimes on the photometric response. For abrupt mass loss (dotted line) the magnification decreases from $A\simeq1.93$ to $A=1$ within $\sim R_E/c$ of $t_f$, and the departure from the constant-mass curve reaches $71\%$ at $t_0$. For smooth mass loss (dashed lines) the light curve remains continuous but becomes asymmetric about $t_0$, and the maximum departure increases with decreasing $\tau$, from $1.6\%$ for $\tau=1000$~d to $48\%$ for $\tau=7$~d. For $\tau=7$~d the lens mass has decreased by $74\%$ at $t_0$, so the magnification decreases after $t_f$ and reaches a maximum of $A=1.95$ about $3$~d before $t_0$. In all smooth cases the departure exceeds $\sigma_A$ between $0.4$~h ($\tau=7$~d) and $2$~d ($\tau=1000$~d) after $t_f$, and remains at $7$ to $47\,\sigma_A$ at $t_0+90$~d, where the constant-mass magnification is $A-1\simeq0.04$ and the lens mass has decreased by $10$ to $94\%$ (dash-dotted line). For $\tau=4\times10^{4}$~d the maximum departure is $0.5\,\sigma_A$ for a mass decrease of $0.3\%$ between $t_f$ and $t_0+90$~d. 

The maximum photometric departure exceeds $18\,\sigma_A$ in every smooth case, including $\tau=1000$~d, for which the astrometric departure remains below $\sigma_\delta$ (Fig.~\ref{fig:astro_ghost}). At fixed $\beta$ the centroid shift decreases monotonically with $M$ [Eq.~(\ref{eq:delta_beta})], so mass loss displaces the centroid towards the unlensed source position, and the departure from the constant-mass track cannot exceed the constant-mass shift. This bound is attained for $M\to0$ at $u=\sqrt2$, where it equals $\theta_{E,i}/\sqrt8\simeq0.42$~mas, or $4.6\,\sigma_\delta$ for the reference event. For abrupt mass loss the centroid returns to the source position at $t_f$, a departure of $3.2\,\sigma_\delta$ that reaches the bound at $t_0+55$~d. For smooth mass loss the departure at $t_0$ is at most $19\,\mu$as, consistent with Eq.~(\ref{eq:response}) for $u\lesssim1$, and increases towards the wings. It exceeds $\sigma_\delta$ after $t_0+72$, $t_0+42$ and $t_0+15$~d for $\tau=200$, $80$ and $7$~d, with maxima within $t_0\pm90$~d of $1.2$, $2.1$ and $4.0\,\sigma_\delta$, and remains below $0.3\,\sigma_\delta$ for $\tau=1000$~d and below $1\,\mu$as for $\tau=4\times10^{4}$~d. In these examples the astrometric departure alone distinguishes the lens from a constant-mass one only for $\tau\lesssim200$~d; for slower mass loss astrometry contributes through the joint analysis with photometry. The signature also differs in form from the photometric one: the centroid track of a lens losing mass is not closed, whereas that of a constant-mass lens is an ellipse.

The departures above are measured with respect to the constant-mass event with the same parameters, whereas an observed event would be compared with the best-fitting constant-mass model, with $t_0$, $u_0$, $t_E$ and, in astrometry, $\theta_E$ free. Section~\ref{sec:fitmaps} repeats the comparison with such fits, with and without microlensing parallax and blending, which also distort the centroid track. The observing window restricts mainly the astrometric signal: within a Roman high-cadence season of $70.5$~d centred on $t_0$~\cite{Kaczmarek2026}, the astrometric departure reaches $0.3$, $0.7$ and $3.0\,\sigma_\delta$ for $\tau=200$, $80$ and $7$~d, and $4.2\,\sigma_\delta$ for abrupt mass loss, so that for $\tau\ge80$~d it exceeds $\sigma_\delta$ only outside a single season. Finite-source effects are neglected throughout.

\section{Discussion}\label{sec:discussion}

\subsection{Detection limits from standard point-lens fits}
\label{sec:fitmaps}

\begin{figure}[!tbp]
\centering
\includegraphics[width=\columnwidth]{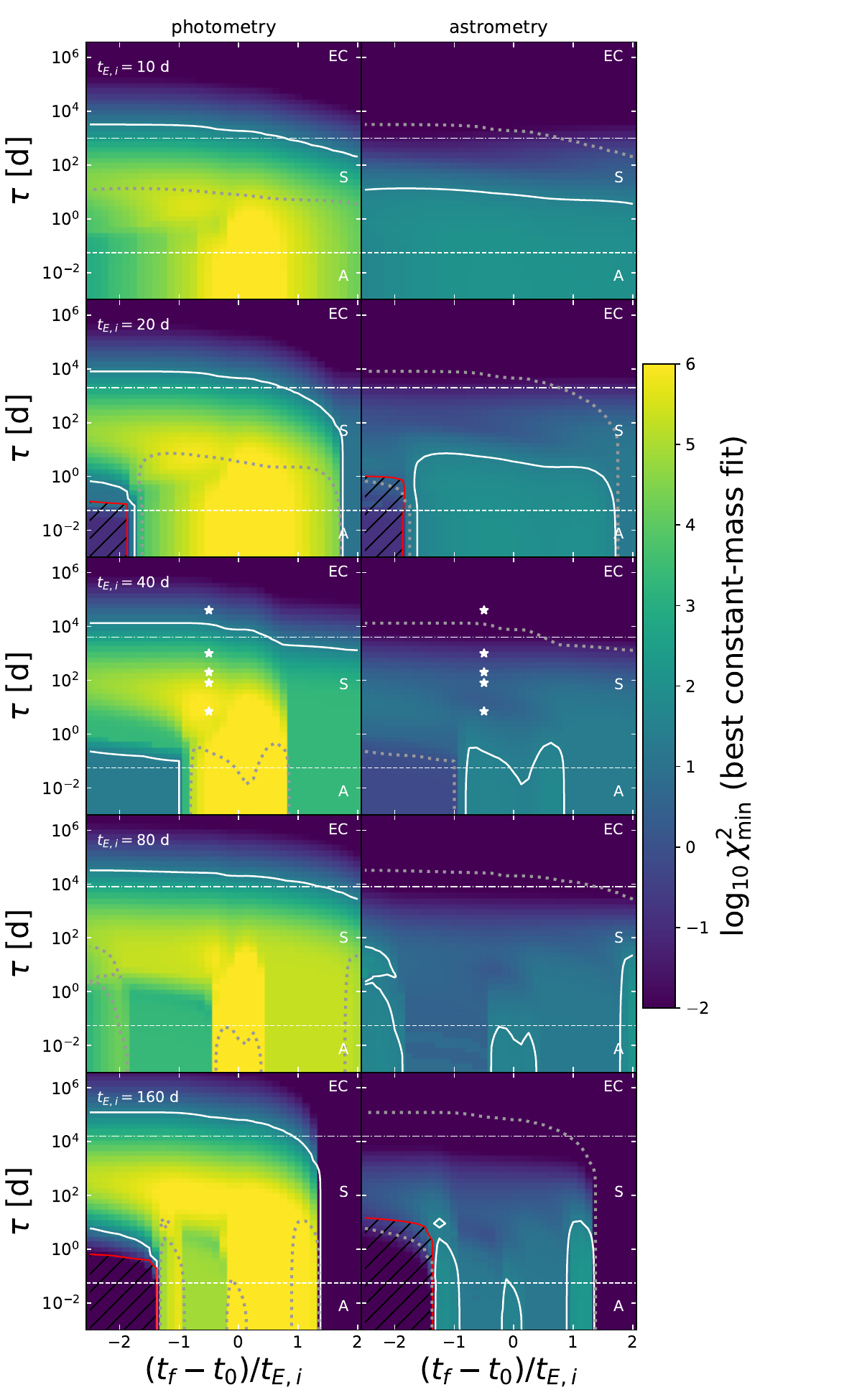}
\caption{Minimum $\chi^2$ of the best constant-mass point-lens fit to the photometric (left) and astrometric (right) data of an event undergoing ghost-star formation, as a function of the formation epoch and the time scale of mass loss, for $t_{E,i}=10$ to $160$~d (top to bottom). We sample the data daily over three $70.5$-d Roman seasons, with $t_0$ at the centre of the middle one. Solid white contours: $\chi^2_{\rm min}=28.7$ ($5\sigma$ for two additional parameters); inside them, no constant-mass lens reproduces the data and the mass loss. Grey dotted contours: the same level for the other channel. Below the dashed line, $\tau=2R_E/c$, the lens loses its mass faster than light crosses the Einstein radius and effectively disappears (A, abrupt regime). Between this line and the dash-dotted line, $\tau=100\,t_{E,i}$, the Einstein radius shrinks while the event is observed (S, smooth regime). Above it, the mass changes by less than about one per cent per Einstein crossing time (EC, effectively constant regime). Hatched regions: the lens loses its mass before the source is magnified and no lensing event is detected. Stars: the cases of Figs.~\ref{fig:phot_ghost} and~\ref{fig:astro_ghost}.}
\label{fig:fitmaps}
\end{figure}

\begin{figure}[!tbp]
\centering
\includegraphics[width=0.9\columnwidth]{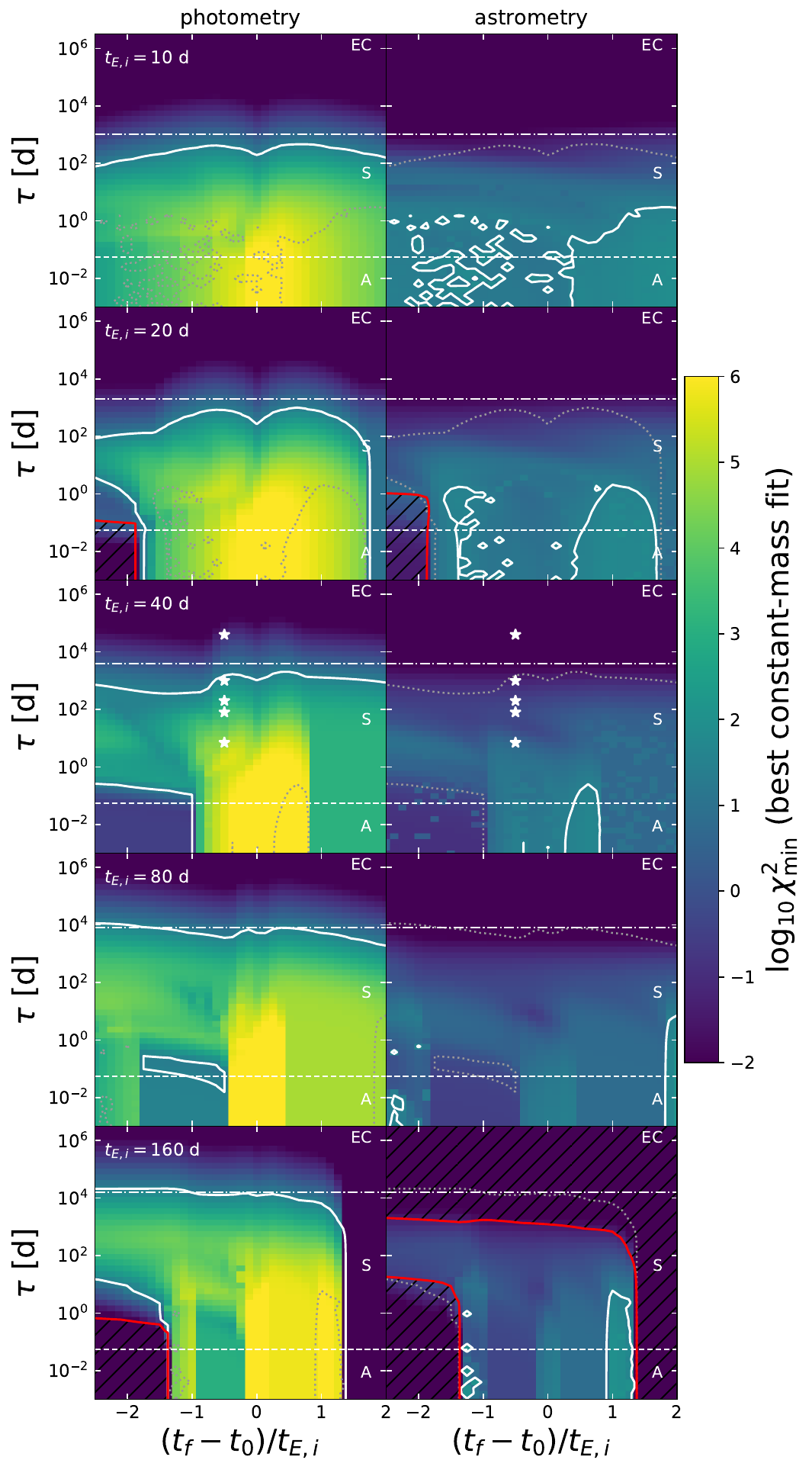}
\caption{Same as Fig.~\ref{fig:fitmaps}, but including microlensing parallax and blending. The simulated events include the annual parallax ($\pi_E\simeq0.10$) and no blended light, and the constant-mass fits add $\pi_{E,E}$, $\pi_{E,N}$ and the source flux fraction $f_s$ as free parameters. In the astrometric panel for $t_{E,i}=160$~d the hatching also extends over the effectively constant regime, because over three seasons the source position and proper motion alone then reproduce the centroid track of a constant-mass event within $5\sigma$.}
\label{fig:fitmaps_px}
\end{figure}

To map the region of the $(t_f,\tau)$ plane in which mass loss is detectable, we fit a constant-mass single-lens model to simulated photometric and astrometric data over a grid of $t_f$ and $\tau$. The simulated events have $t_{E,i}=10$, $20$, $40$, $80$ and $160$~d, with $M_i$, $D_L$, $D_S$ and $u_0$ fixed at their reference values, so that $\theta_{E,i}$ is common to all events and only the relative proper motion changes. For each event and each pair $(t_f,\tau)$, $A(t)$ and $\delta(t)$ are sampled once per day, with the daily-stacked uncertainties $\sigma_A$ and $\sigma_\delta$, over three $70.5$-d high-cadence seasons separated by half a year, with $t_0$ at the centre of the middle one~\cite{Kaczmarek2026}. The photometric data are fitted by minimising
\begin{equation}\label{eq:chi2phot}
\chi^2_A=\sum_k\left[\frac{A(t_k)-A_c(t_k;t_0,u_0,t_E)}{\sigma_A}\right]^2,
\end{equation}
where $A(t_k)$ is the magnification of the event with mass loss at the observing epochs $t_k$, and $A_c$ is that of a constant-mass lens, the standard model for a single-lens event, Eqs.~(\ref{eq:u}) and~(\ref{eq:magnification}). The astrometric data are fitted independently by minimising

\begin{equation}\label{eq:chi2ast}
\chi^2_\delta=\sum_k\frac{\left|\boldsymbol{\delta}(t_k)-\boldsymbol{\delta}_c(t_k;t_0,u_0,t_E,\theta_E)-\boldsymbol{x}_S-\boldsymbol{\mu}_S\,t_k\right|^2}{\sigma_\delta^2},
\end{equation}

where $\boldsymbol{\delta}$ is the two-dimensional centroid shift of the event with mass loss, $\boldsymbol{\delta}_c=\theta_E\,\boldsymbol{u}/(u^2+2)$ is that of a constant-mass lens [Eq.~(\ref{eq:centroid_shift})] with $\boldsymbol{u}=[(t-t_0)/t_E,\,u_0]$, and $\boldsymbol{x}_S$ and $\boldsymbol{\mu}_S$ are the unknown source position and proper motion, with $t_k$ measured from the centre of the middle season. Joint fits of both data sets, sharing $t_0$, $u_0$ and $t_E$, have been used to measure the mass of an isolated black hole~\cite{Sahu2022,Lam2022}; we fit them separately to isolate the sensitivity to each observable. For noiseless data $\chi^2_{\rm min}$ equals the expected $\Delta\chi^2$ between the best constant-mass model and the true event, and we consider the constant-mass model rejected for $\chi^2_{\rm min}>28.7$, i.e. $5\sigma$ for the two additional parameters $t_f$ and $\tau$. 
Regions where the data are consistent with no lensing contain no event and are hatched in Fig.~\ref{fig:fitmaps} and \ref{fig:fitmaps_px}. The maps also assume that the event has been selected as microlensing, which excludes cases in which the lens disappears early in the rise of the light curve. Without noise realisations, blending or parallax, they represent the most favourable case for a single event; parallax and blending are added below.

In photometry the best constant-mass model departs from the data by more than $5\sigma$ over most of the $(t_f,\tau)$ plane (Fig.~\ref{fig:fitmaps}, left). For $t_f\lesssim t_0$ this holds up to $\tau_{\max}$ between $200$ and $500\,t_{E,i}$, from $2\times10^{3}$~d for $t_{E,i}=10$~d to $8\times10^{4}$~d for $t_{E,i}=160$~d, and the limit decreases as $t_f$ moves past $t_0$, since a smaller part of the event is affected, to $\sim10\,t_{E,i}$ for $t_f=t_0+2\,t_{E,i}$. The signal is absorbed only when rapid mass loss is completed before the source is magnified, so that the event resembles that of a constant-mass lens of lower mass or is not detected. $\chi^2_{\rm min}$ reaches $10^{5}$ to $10^{7}$ for $t_f$ within one Einstein crossing time before $t_0$ and $\tau<t_{E,i}$, the region that contains all smooth and abrupt cases of Fig.~\ref{fig:phot_ghost}. A photometric rejection, however, establishes only that the event is anomalous: light-curve asymmetries have other origins (Sec.~\ref{sec:competing}), and photometry alone cannot attribute them to a change of the lens mass.

The astrometric fit behaves differently (Fig.~\ref{fig:fitmaps}, right). For $t_{E,i}\ge40$~d and $t_f$ within the middle season, the best constant-mass model departs from the data by more than $5\sigma$ only for $\tau\lesssim0.4$~d. For $t_{E,i}=80$ and $160$~d the adjacent seasons cover $u\simeq1$ to $2.7$, where the centroid shift is close to its maximum at $u=\sqrt2$, and formation in those seasons is detected up to $\tau\simeq36$ and $9$~d. For shorter events the region extends to $\tau\lesssim1$ to $6$~d for $t_{E,i}=20$~d and $\tau\lesssim2$ to $9$~d at all $t_f$ for $t_{E,i}=10$~d, because a single season then covers the wings of the event, where the centroid departure is largest [Eq.~(\ref{eq:response})]. For $t_{E,i}=40$~d and $\tau=7$~d the departure from the true constant-mass track, $\Delta\chi^2\simeq550$ over the three seasons, falls to $\chi^2_{\rm min}\simeq4$ after the fit: a constant-mass lens with a smaller $\theta_E$ and adjusted $u_0$ and $t_E$ reproduces the deformed track, and the source proper motion absorbs the residual drift. A standalone astrometric fit is therefore a poor detector of smooth mass loss. In events flagged by photometry, however, the light curve fixes $t_0$, $u_0$ and $t_E$ and removes the freedom that the standalone fit uses to absorb the signal; the astrometric data can then be tested directly for a time-dependent $\theta_E$, for instance by comparing the Einstein radius inferred before and after closest approach. Quantifying this gain requires a joint model with a time-dependent mass, which we leave for future work.

Microlensing parallax and blending enter any fit to real events of this duration and give the constant-mass model additional freedom (Fig.~\ref{fig:fitmaps_px}). The simulated events include the annual parallax, $\pi_E=\pi_{\rm rel}/\theta_{E,i}\simeq0.10$ for our geometry, and no blended light; the constant-mass models add the source flux fraction $f_s$ and the parallax vector $\boldsymbol{\pi}_E=(\pi_{E,E},\pi_{E,N})$, which displaces the lens-source trajectory according to the motion of the observer~\cite{Gould2004},
\begin{equation}\label{eq:upx}
\boldsymbol{u}=(u_\parallel,u_\perp),\;
u_\parallel=\frac{t-t_0}{t_E}+\boldsymbol{\pi}_E\cdot\Delta\boldsymbol{s},\;
u_\perp=u_0-\boldsymbol{\pi}_E\times\Delta\boldsymbol{s},
\end{equation}
where $u_\parallel$ and $u_\perp$ are the components of $\boldsymbol{u}$ parallel and perpendicular to the lens-source relative motion, and $\Delta\boldsymbol{s}(t)$ is the displacement of the observer projected on the sky, in AU, relative to its position and velocity at the centre of the middle season. The fitted quantities become
\begin{equation}\label{eq:chi2phot_px}
\chi^2_A=\sum_k\left[\frac{A(t_k)-f_sA_c-1+f_s}{\sigma_A}\right]^2
\end{equation}
and
\begin{equation}\label{eq:chi2ast_px}
\chi^2_\delta=\sum_k\frac{\left|\boldsymbol{\delta}(t_k)-\dfrac{f_sA_c\,\boldsymbol{\delta}_c}{f_sA_c+1-f_s}-\boldsymbol{x}_S-\boldsymbol{\mu}_S\,t_k\right|^2}{\sigma_\delta^2},
\end{equation}
with $A_c$ and $\boldsymbol{\delta}_c$ evaluated along the trajectory of Eq.~(\ref{eq:upx}). We leave $\boldsymbol{\pi}_E$ unconstrained, so that Fig.~\ref{fig:fitmaps_px} gives a pessimistic limit, complementary to the optimistic one of Fig.~\ref{fig:fitmaps}. The photometric limit decreases by a factor of $4$ to $6$, to $\tau_{\max}$ between $35$ and $130\,t_{E,i}$ ($350$~d for $t_{E,i}=10$~d to $2\times10^{4}$~d for $t_{E,i}=160$~d), which corresponds to a decrease of the lens mass by $5$ to $10\%$ during the event. The four smooth cases of Fig.~\ref{fig:phot_ghost} still depart from the best constant-mass model by more than $5\sigma$, with $\chi^2_{\rm min}$ from $58$ ($\tau=1000$~d) to $5\times10^{4}$ ($\tau=7$~d), whereas the effectively constant case is absorbed. The absorbing solutions, however, require $|\boldsymbol{\pi}_E|\simeq0.5$ to $2.5$, five to twenty-five times the true value (Appendix~\ref{app:fits}). Combined with the $\theta_E$ of the astrometric fit, they imply lens masses $M=\theta_E/(\kappa\pi_E)\simeq0.05$ to $0.3\,M_\odot$, where $\kappa=4G/(c^2\,{\rm AU})\simeq8.14$~mas\,$M_\odot^{-1}$, instead of $1.4\,M_\odot$. Such solutions would be disfavoured by a Galactic prior on $\boldsymbol{\pi}_E$ or by a joint photometric and astrometric fit, and with $\boldsymbol{\pi}_E$ fixed at its true value the sensitivity of Fig.~\ref{fig:fitmaps} is recovered (Appendix~\ref{app:fits}). The limit for a real event therefore lies between those of Figs.~\ref{fig:fitmaps} and~\ref{fig:fitmaps_px}, depending on how well the parallax is constrained. In astrometry the detected region of the $(t_f,\tau)$ plane shrinks by a factor of $2$ to $4$, and the largest detectable $\tau$ decreases from between $0.4$ and $36$~d to between $0.2$ and $6$~d, depending on $t_{E,i}$; with eleven free parameters this fit has several local minima, and although we explore it from 20 starting points its contours remain noisy for $t_{E,i}=10$ and $20$~d.

The detectable phase is short. Because the mass law is self-similar, formation that began at $t_f<t_0$ appears during the event as mass loss with an effective time scale $\tau+(t_0-t_f)$, so that a signature is present only if formation began less than $\sim\tau_{\max}$ before closest approach, i.e. within $\sim25$~yr for $t_{E,i}=40$~d. The expected number of detections is then $\lambda\simeq f_{\rm g}\,N_{\rm NS}\,\tau_{\max}/T$, where $N_{\rm NS}\sim100$ is the number of neutron-star events in the Roman survey~\cite{Kaczmarek2026}, $f_{\rm g}$ the fraction of neutron stars that form a ghost star, and $T\sim10^{10}$~yr the age of the neutron-star population; the result does not depend on when in its life a neutron star forms a ghost star. Even for $f_{\rm g}=1$, $\lambda\sim10^{-7}$, and a detection by Roman would be fortunate rather than expected. Since $\lambda$ grows with the number of neutron-star events observed with photometric and astrometric precision, future surveys will increase it, and the absence of such signatures in growing samples will constrain $f_{\rm g}$.

The low rate does not remove the need to characterise the signature, because the interpretation of an anomalous event is not fixed by its first analysis. Catalogues of anomalous events have been compiled since the early surveys~\cite{Jaroszynski2006}, and their reanalysis has replaced binary-source solutions with binary-lens ones~\cite{Jeong2015}, while systematic searches of KMTNet data have explained events that neither binary-lens nor binary-source models could reproduce by adding a further lens or source~\cite{Han2023,Han2024}. A time-dependent lens mass adds a physically defined alternative to this hierarchy of models, and one that Roman can test simultaneously in photometry and astrometry. The aim of this work is therefore not to motivate a dedicated search, but to establish the signature by which such an event could be recognised, and distinguished from conventional effects, should it occur.

\subsection{Distinguishing mass loss from competing effects}\label{sec:competing}

A photometric rejection of the constant-mass model does not identify its cause. Annual parallax and acceleration of the lens or the source also make the light curve asymmetric~\cite{Smith2003}, as can a companion to either object, and binarity deforms the centroid track as well~\cite{Han2001Source,Han2001Lens,Nucita2016}. Parallax alone is sufficient to hide slow mass loss: when it is left unconstrained, together with blending, the constant-mass model reproduces light curves with $\tau\gtrsim35$ to $130\,t_{E,i}$ that the fits without it reject (Sec.~\ref{sec:fitmaps}). The astrometric track is no less ambiguous, because a constant-mass lens with a smaller $\theta_E$ reproduces most of the departure caused by smooth mass loss. Attributing an anomaly to mass loss therefore requires a property that these effects do not share.

The Einstein radius provides this property. Parallax and acceleration modify the angular separation $\beta(t)$ but leave $\theta_E$ constant, whereas mass loss leaves $\beta(t)$ unchanged and reduces $\theta_E\propto M^{1/2}$. The two observables together separate these cases: for a point lens and an unblended source, the magnification determines $u(t)$ through Eq.~(\ref{eq:magnification}), and the centroid shift then gives
\begin{equation}\label{eq:thetaE_t}
\theta_E(t)=\delta(t)\,\frac{u^2(t)+2}{u(t)}
\end{equation}
at each epoch, whatever the trajectory. A trajectory effect returns a constant value, whereas mass loss returns a constant value before $t_f$ and $\theta_{E,i}\,[1+(t-t_f)/\tau]^{-1/2}$ after it. A single function $M(t)$ must therefore reproduce both data sets. Binary lenses and binary sources do not obey the point-lens relations, so their inferred $\theta_E(t)$ need not be constant; they must be excluded by fitting them explicitly.

The astrometric precision sets the range of $\tau$ over which this decrease can be measured. For the reference event, the maximum astrometric departure within $t_0\pm90$~d is $4.0$, $2.1$ and $1.2\,\sigma_\delta$ for $\tau=7$, $80$ and $200$~d, but remains below $0.3\,\sigma_\delta$ for $\tau=1000$~d, whereas the photometric departure exceeds $18\,\sigma_A$ in all four cases (Sec.~\ref{sec:ghost_signal}). Mass loss with $\tau\gtrsim200$~d is thus detectable in photometry, but its attribution to a decreasing $\theta_E$ is limited by the astrometry. These values refer to single daily-stacked epochs; a joint fit combines all epochs and may extend the range. For slower mass loss the main contaminant is parallax, and the lens mass provides a further test: the parallax solutions that absorb the signal imply $M\simeq0.05$ to $0.3\,M_\odot$ (Sec.~\ref{sec:fitmaps}), well below the mass of a neutron star.

Establishing the slowest mass loss that can be attributed to the lens requires a joint fit of both data sets with a time-dependent mass, compared with constant-mass models that include parallax, blending, xallarap, lens and source acceleration, and binarity. The source position and proper motion must be fitted simultaneously, since $\delta(t)$ is measured relative to the unlensed source, as must the blended flux, which alters both $u(t)$ and $\delta(t)$. The maps of Sec.~\ref{sec:fitmaps} are a first step: they contain no noise realisations, include parallax and blending for a single lens-source geometry, and fit the two data sets separately. Published forecasts for Roman do not fill this gap. They predict per cent-level precision on $\theta_E$ for favourable stellar-mass black-hole events~\cite{SajadianSahu2023} and quantify how the astrometric signal depends on source magnitude and precision~\cite{Fardeen2024}, but they assume a constant $\theta_E$ and therefore do not constrain its evolution during an event.

\section{Concluding remarks}\label{sec:conclusions}

General relativity admits static configurations of zero total mass~\cite{Herrera2024} and an exact solution that evolves into one~\cite{Herrera2025}. These are mathematical statements: no known physics predicts that the process occurs. The solutions do fix what any formation event must involve, and these requirements determine how it could be detected.

We have computed the photometric and astrometric signatures of a neutron-star lens with initial mass $M_i=1.4\,M_\odot$ whose mass decreases as $M\propto[1+(t-t_f)/\tau]^{-1}$, the late-time law of the ghost-star formation model of Ref.~\cite{Herrera2025}, and compared them with constant-mass fits at the daily-stacked precision of the Roman Galactic Bulge Time Domain Survey, for $t_{E,i}=10$ to $160$~d and with and without microlensing parallax and blending.

\emph{Abrupt regime.} This regime, although extreme, is not excluded by the formation model~\cite{Herrera2025}. As expected for a lens that disappears at $t_f$, the photometric signature is unambiguous: for $t_f$ during the magnified part of the event, the constant-mass fit to the photometry is rejected with $\chi^2_{\rm min}\sim10^{5}$ to $10^{7}$, and for $t_f$ within an observing season, astrometry alone detects the return of the centroid to the source position for all $t_{E,i}$ when parallax and blending are neglected. With both included, astrometry alone still detects abrupt mass loss for some formation epochs at every $t_{E,i}$. For $t_{E,i}=80$ and $160$~d, however, these epochs lie only in the adjacent seasons, and for the reference case $\chi^2_{\rm min}$ falls from $41$ to $26$, below the threshold (Appendix~\ref{app:fits}).
 Recovering this limit is a consistency check of the method rather than a result in itself. In practice the signature is relevant only if the lens disappears after the event has been identified as microlensing, near or after its peak: a light curve truncated early in its rise would not be selected for analysis, and one truncated in the far tail, where $A-1<\sigma_A$, is indistinguishable from a complete event.

\emph{Smooth regime.} Photometry detects smooth mass loss for all $t_{E,i}$ considered: for the reference event the constant-mass fit gives $\chi^2_{\rm min}$ from $3.4\times10^{3}$ ($\tau=1000$~d) to $9.5\times10^{5}$ ($\tau=7$~d), and all four cases remain detected when parallax and blending are included in the fit.
 Astrometry alone detects it only in short events, $\tau\lesssim2$ to $9$~d for $t_{E,i}=10$~d and $\tau\lesssim1$ to $6$~d for $t_{E,i}=20$~d, for which a single season covers the wings of the event, and in longer events only when formation begins in the wings; otherwise a constant-mass track with a smaller $\theta_E$ reproduces most of the departure. There, astrometry contributes through the joint analysis, confirming that a photometric anomaly arises from a decreasing $\theta_E$. Within the formation model, this regime requires a final radius $R_\infty\simeq0.6$ to $7\,R_\odot$ rather than a neutron-star radius.

\emph{Effectively constant regime.} The photometric detection limit lies at $\tau_{\max}\simeq200$ to $500\,t_{E,i}$ for formation beginning within one Einstein crossing time before $t_0$, which corresponds to a decrease of the lens mass by about $1\%$ between $t_f$ and $t_0+2t_{E,i}$. In units of time, it increases from $\sim2\times10^{3}$~d for $t_{E,i}=10$~d to $\sim8\times10^{4}$~d for $t_{E,i}=160$~d, so that long events are the most sensitive to slow mass loss. An unconstrained microlensing parallax lowers the limit by a factor of $4$ to $6$, to between $35$ and $130\,t_{E,i}$, or a mass decrease of $5$ to $10\%$ during the event; this is a pessimistic bound, since the absorbing solutions imply lens masses well below that of a neutron star, and an independent measurement of the parallax restores the sensitivity of the fits without it.

\begin{acknowledgement}
A.N.-C. is grateful to Cl\'ement Ranc for many enriching discussions on microlensing and for generously sharing stories from the field. L.A.N. acknowledges financial sponsorship from the Vicerrectoría de Investigación y Extensión de la Universidad Industrial de Santander and the Universidad de Salamanca through research mobility programs. L.A.N. also thanks the Departamento de Matemáticas Aplicadas, Universidad de Salamanca, for their hospitality. J.O. expresses gratitude for financial support from the Spanish Ministerio de Ciencia, Innovación y Universidades, Grant number PGC2018-096038-B-I00, and the Junta de Castilla y Le\'on, Grant number SA096P20.
\end{acknowledgement}

\appendix

\section{Breaking the Paczyński symmetry}
\label{AppendixBreaking}
For a constant-mass point lens and rectilinear relative motion, the microlensing light curve is symmetric about the time of closest approach $t_0$. Indeed, the dimensionless lens-source
separation is given by
\begin{equation}
u(t)=
\sqrt{
u_0^2+
\left(\frac{t-t_0}{t_E}\right)^2
},
\end{equation}
and therefore
\begin{equation}
u(t_0+\Delta t)=u(t_0-\Delta t).
\end{equation}
Consequently, the standard Paczyński magnification,
\begin{equation}
A(t)=
\frac{u^2(t)+2}
{u(t)\sqrt{u^2(t)+4}},
\end{equation}
satisfies
\begin{equation}
A(t_0+\Delta t)=A(t_0-\Delta t).
\end{equation}

The situation changes when the gravitational mass of the lens depends on time. Here $M(t)$ follows Eq.~(\ref{eq:Mt}), which takes its functional form from the formation model (Appendix~\ref{AppendixFormation}) with $\tau$ as a free parameter. The Einstein radius consequently
becomes time-dependent,
\begin{equation}
R_E(t)=
\sqrt{
\frac{4G M(t)}{c^2}
\frac{D_LD_{LS}}{D_S}
}.
\end{equation}

The dimensionless lens-source separation must therefore be written as
\begin{equation}
u(t)=
\frac{
\sqrt{b^2+v_\perp^2(t-t_0)^2}
}{
R_E(t)
}.
\end{equation}
Equivalently,
\begin{equation}
u(t)=
\frac{
\sqrt{b^2+v_\perp^2(t-t_0)^2}
}{
\sqrt{
\dfrac{4G M(t)}{c^2}
\dfrac{D_LD_{LS}}{D_S}
}
}.
\end{equation}

Although the geometrical trajectory remains symmetric around
$t=t_0$, the time dependence of the mass generally implies
\begin{equation}
M(t_0+\Delta t)
\neq
M(t_0-\Delta t),
\end{equation}
and hence
\begin{equation}
u(t_0+\Delta t)
\neq
u(t_0-\Delta t).
\end{equation}
The resulting magnification,
\begin{equation}
A(t)=
\frac{u^2(t)+2}
{u(t)\sqrt{u^2(t)+4}},
\end{equation}
is therefore no longer necessarily symmetric about $t_0$:
\begin{equation}
\boxed{
A(t_0+\Delta t)\neq A(t_0-\Delta t)
}.
\end{equation}

This provides a potentially distinctive observational signature of a time-dependent gravitational mass. In particular, an asymmetry in a microlensing event that cannot be explained by lens-source kinematics could, within the present model, relate to the evolution of the gravitational mass of the compact object.

\section{Constant-mass fits to the reference cases}\label{app:fits}

\begin{figure*}[!tbp]
\centering
\includegraphics[width=0.8\textwidth]{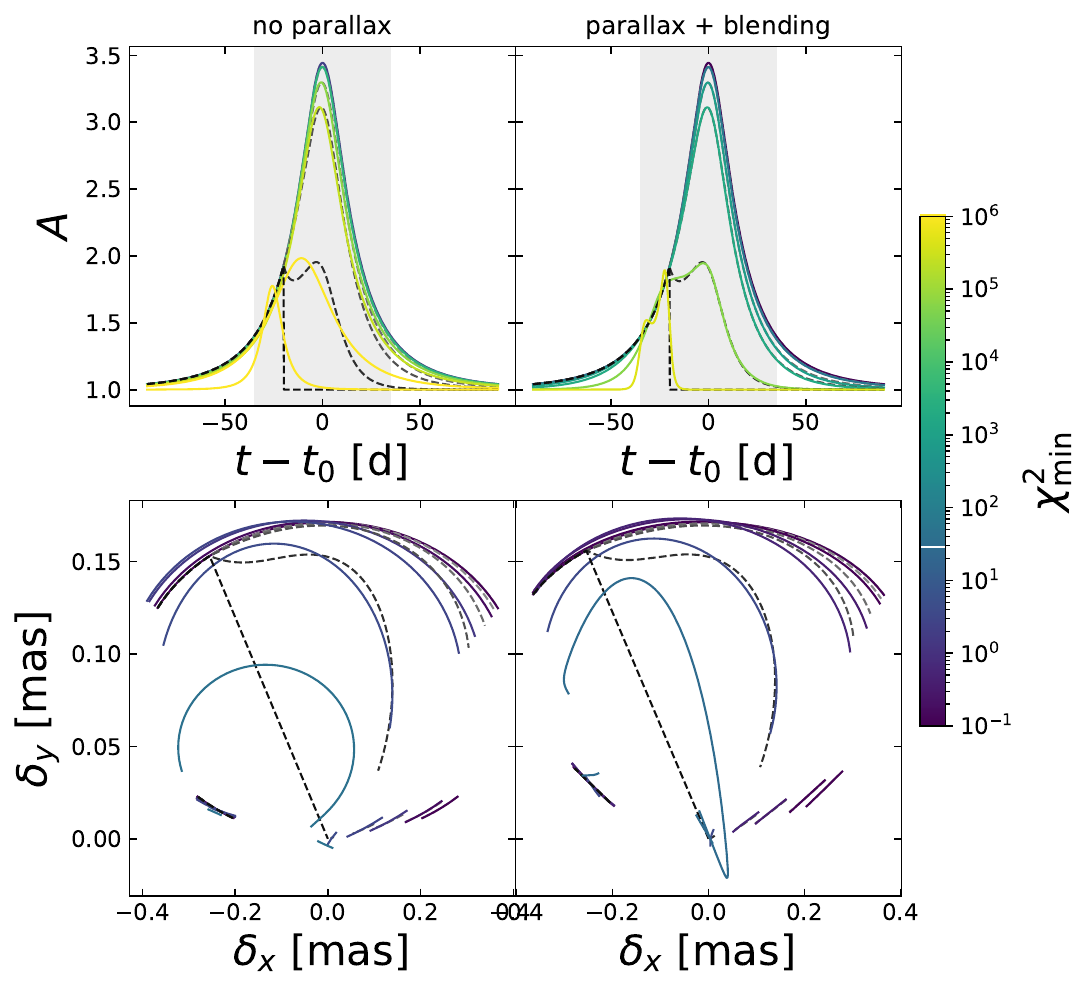}
\caption{Best constant-mass fits to the six cases of Figs.~\ref{fig:phot_ghost} and~\ref{fig:astro_ghost} ($t_{E,i}=40$~d, $t_f=t_0-20$~d), without (left) and with (right) microlensing parallax and blending. Top: magnification; the shaded band marks the middle observing season. Bottom: centroid track over the three seasons. Dashed grey lines: true event with mass loss. Solid lines: best-fit constant-mass model, coloured by its $\chi^2_{\rm min}$; the white mark on the colour bar indicates the detection threshold, $\chi^2_{\rm min}=28.7$.}
\label{fig:fitval}
\end{figure*}

Figures~\ref{fig:fitmaps} and~\ref{fig:fitmaps_px} reduce each fit to a single number, $\chi^2_{\rm min}$. To show what the constant-mass models absorb, and why parallax and blending lower the detection limits, Fig.~\ref{fig:fitval} shows the best-fit models themselves for the six cases of Figs.~\ref{fig:phot_ghost} and~\ref{fig:astro_ghost} ($t_{E,i}=40$~d, $t_f=t_0-20$~d). The data are sampled as in Sec.~\ref{sec:fitmaps}, and the fits minimise Eqs.~(\ref{eq:chi2phot}) and~(\ref{eq:chi2ast}) without parallax (left) and Eqs.~(\ref{eq:chi2phot_px}) and~(\ref{eq:chi2ast_px}) with parallax and blending (right). The $\chi^2_{\rm min}$ values quoted below are those of these fits at the exact values of $\tau$; they differ slightly from the map values, which are read off a discrete grid.

Without parallax (Fig.~\ref{fig:fitval}, top left), the constant-mass fit can only produce a symmetric light curve. To follow the mass loss, it moves the peak earlier, by $0.2$ to $1.7$~d for $\tau=1000$ to $80$~d, and shortens the event, from $t_E=40$~d to between $36.2$ and $39.6$~d, but it cannot reproduce the faster decline after the peak. The largest residuals therefore lie on the falling wing, at the end of the middle season, where they reach $11$, $46$ and $84\,\sigma_A$ for $\tau=1000$, $200$ and $80$~d. For $\tau=7$~d the asymmetry is strong enough that the residuals reach $200\,\sigma_A$ near the peak. The resulting $\chi^2_{\rm min}\simeq3.4\times10^{3}$, $6.2\times10^{4}$, $2.5\times10^{5}$ and $9.5\times10^{5}$ place all smooth cases far above the detection threshold, and the abrupt case reaches $1.4\times10^{6}$, whereas the effectively constant case, $\chi^2_{\rm min}\simeq2.4$, is absorbed.

With parallax and blending (Fig.~\ref{fig:fitval}, top right), the parallax term in Eq.~(\ref{eq:upx}) can accelerate the trajectory asymmetrically and follow the faster decline after the peak. For $\tau=1000$, $200$ and $80$~d the best fits have $|\boldsymbol{\pi}_E|\simeq0.5$, $1.8$ and $2.5$, compared with the true value of $0.10$, together with $f_s\simeq1.0$, $0.81$ and $0.47$ and $t_E\simeq41$, $51$ and $81$~d. The residuals on the falling wing disappear, and the remaining ones concentrate at $t_f$, where the onset of mass loss produces a kink that a smooth trajectory cannot follow; they reach $2$, $7$ and $12\,\sigma_A$. The resulting $\chi^2_{\rm min}\simeq58$, $780$ and $1.8\times10^{3}$ are one to two orders of magnitude below those without parallax, though still above the detection threshold, as is $\chi^2_{\rm min}\simeq5\times10^{4}$ for $\tau=7$~d. This is the origin of the lower photometric limits of Fig.~\ref{fig:fitmaps_px}. The absorption is due to parallax alone: with $\boldsymbol{\pi}_E$ fixed at its true value, $\chi^2_{\rm min}$ returns to $3.3\times10^{3}$, $6.2\times10^{4}$ and $2.4\times10^{5}$ even with $f_s$ free. The absorbing solutions also require low projected lens velocities, $\tilde v={\rm AU}/(\pi_Et_E)\simeq85$, $19$ and $9$~km\,s$^{-1}$ for $\tau=1000$, $200$ and $80$~d, compared with $430$~km\,s$^{-1}$ for the simulated event. The last two are below the orbital speed of the Earth, a regime in which parallax can produce several peaks in the light curve and which is expected to be rare~\cite{Smith2002}. An independent measurement of the microlens parallax therefore restores the sensitivity of Fig.~\ref{fig:fitmaps}.

In astrometry (Fig.~\ref{fig:fitval}, bottom row) the standalone fit already absorbs the smooth cases without parallax. Because $\theta_E$ is free, the fit replaces the shrinking Einstein radius with a smaller constant one, $\theta_E/\theta_{E,i}\simeq0.99$, $0.95$, $0.90$ and $0.62$ for $\tau=1000$, $200$, $80$ and $7$~d, while $t_0$, $u_0$, $t_E$ and the source position adjust the shape of the track. At every sampled epoch the fitted track stays within $0.1$ to $0.4\,\sigma_\delta$ of the true one, giving $\chi^2_{\rm min}\simeq0.2$ to $4$. Only the abrupt case, in which the centroid jumps to the source position at $t_f$, leaves residuals of $1.6\,\sigma_\delta$ at that epoch and is detected, with $\chi^2_{\rm min}\simeq41$. Parallax and blending add little to this freedom: the smooth cases remain absorbed ($\chi^2_{\rm min}\simeq0.06$ to $3.7$), and the abrupt case drops to $\chi^2_{\rm min}\simeq26$, just below the threshold. This is why the astrometric columns of Figs.~\ref{fig:fitmaps} and~\ref{fig:fitmaps_px} both show little sensitivity to smooth mass loss, while in Fig.~\ref{fig:fitmaps_px} abrupt mass loss before the peak of a $t_{E,i}=40$~d event is no longer detected.

\section{A model of ghost-star formation}\label{sec:formation}
\label{AppendixFormation}
The model in Ref.~\cite{Herrera2025} is built on heuristic conditions (quasi-homologous evolution, an asymptotically vanishing complexity factor, and $B=1$). Its metric functions are
\begin{equation}
A=1-\frac{x^2}{2t^{*2}},\quad
R=\frac{r_{\Sigma(e)}}{2}\,x^2\,e^{-1/t^*}e^{x^2/(4t^{*2})},
\quad t^*>\frac{1}{\sqrt2},
\label{eq:HDOmetric}
\end{equation}
so the boundary expands towards the areal radius $R_\infty~=~r_{\Sigma(e)}/2$. The mass function on $\Sigma^{(e)}$ is
\begin{equation}
\frac{M(t)}{r_{\Sigma(e)}}=\frac{\Psi}{4}\left[1
+\frac{\Psi^2(2t^*-1)^2}{4t^{*2}(2t^{*2}-1)^2}
-\frac{\Psi^2(4t^{*2}+1)^2}{16t^{*4}}\right],
\label{eq:Mexact}
\end{equation}
with $\Psi\equiv e^{-1/t^*+1/(4t^{*2})}$, which vanishes as $t^*\to\infty$ (Eq.~(91) of Ref.~\cite{Herrera2025}). At late times
\begin{equation}
\frac{M(t)}{r_{\Sigma(e)}}=\frac{1}{2t^*}-\frac{5}{4t^{*2}}
+\frac{47}{24t^{*3}}+\mathcal{O}(t^{*-4}).
\label{eq:Mlate}
\end{equation}
Keeping the leading term and writing $M(t_f)=M_i$ gives Eq.~(\ref{eq:Mt}) with
\begin{equation}
\tau=\frac{2R_\infty^2}{M_i}\simeq25\,{\rm d}
\left(\frac{R_\infty}{R_\odot}\right)^2\left(\frac{M_i}{M_\odot}\right)^{-1},
\qquad t_f^*=\frac{R_\infty}{M_i}.
\label{eq:tau}
\end{equation}
The leading term is accurate to 10\% only for $t^*\gtrsim25$, i.e. $R_\infty\gtrsim25\,M_i$ ($\approx57$~km for $M_i=1.4\,M_\odot$). The exact
law~(\ref{eq:Mexact}) is not monotonic: $M$ increases between $t^*\simeq1.00$ and $1.66$, where $M/r_{\Sigma(e)}$ reaches $0.0871$. A $1.4\,M_\odot$ object therefore lies on the decreasing branch only if $R_\infty\geq11.9$~km. For $R_\infty=12$~km, formation starts at $t_f^*\simeq2.0$, where the exact e-folding time of the mass is $\simeq1.4$~ms, compared with $0.46$~ms from Eq.~(\ref{eq:tau}). In either case, a neutron-star lens is in the abrupt regime. For neutron-star radii we therefore use Eq.~(\ref{eq:Mt}) as an extrapolation of the model; for the smooth regime ($\tau=7$ to $1000$~d, $R_\infty\simeq0.6$ to $7\,R_\odot$ at $1.4\,M_\odot$) we treat it as a phenomenological test function with $\tau$ free.

\bibliographystyle{apsrev4-2}
\bibliography{biblio}

\end{document}